%% file: main.tex
\documentclass[journal=jctcce,layout=twocolumn,manuscript=article]{achemso}

\usepackage[dvipsnames,x11names]{xcolor}
\usepackage[utf8]{inputenc}
\usepackage[english]{babel}
\usepackage[version=4]{mhchem}
\usepackage{graphicx}
\usepackage{tabularx}
\usepackage{epstopdf}
\usepackage{amssymb}
\usepackage{enumitem}
\usepackage{amsmath}
\usepackage{amsthm}
\usepackage{siunitx}
\usepackage{mathtools}
\DeclareCaptionLabelSeparator{none}{. }
\usepackage{soul}
\usepackage{lmodern}
\usepackage[T1]{fontenc}
\usepackage{makecell}
\usepackage{subcaption}
\usepackage{multirow}
\usepackage{array}
\usepackage{times}
\usepackage{pdfpages}
\usepackage{stix}
\usepackage[colorlinks=true,plainpages=false]{hyperref}
\hypersetup{pdftitle={CVdiscovery},
            colorlinks=true,
            citecolor = {cyan},
	        linkcolor = {blue},
            urlcolor  = {purple}
}
\usepackage{orcidlink}
\usepackage[normalem]{ulem}
\usepackage{cuted}
\usepackage{caption}
\usepackage{calrsfs}
\usepackage{comment}

\DeclareMathAlphabet{\pazocal}{OMS}{zplm}{m}{n}
\mciteErrorOnUnknownfalse
\newcommand*{\figref}[1]{%
  \hyperref[{#1}]{%
    Figure~\ref*{#1}%
  }%
}
\renewcommand*{\eqref}[1]{%
  \hyperref[{#1}]{%
    eq~\ref*{#1}%
  }%
}
\newcommand*{\tabref}[1]{%
  \hyperref[{#1}]{%
    Table~\ref*{#1}%
  }%
}

\newcommand*{\ceqref}[1]{%
  \hyperref[{#1}]{%
    Eq~\ref*{#1}%
  }%
}
\input{newcommand.tex}

\author{Cheng Giuseppe Chen~\orcidlink{0000-0003-3553-4718}}
\affiliation{Laboratoire de Physique et Chimie Théoriques, Unit\'e Mixte de Recherche n$^\circ$7019, Universit\'e de Lorraine, B.P. 70239, 54506 Vand\oe uvre-l\`es-Nancy cedex, France}
\author{Radu A. Talmazan~\orcidlink{0000-0001-6678-7801}}
\affiliation{Laboratoire de Physique et Chimie Théoriques, Unit\'e Mixte de Recherche n$^\circ$7019, Universit\'e de Lorraine, B.P. 70239, 54506 Vand\oe uvre-l\`es-Nancy cedex, France}

\author{Chenyu Tang~\orcidlink{0000-0002-6914-7348}}
\affiliation{Laboratoire de Physique et Chimie Théoriques, Unit\'e Mixte de Recherche n$^\circ$7019, Universit\'e de Lorraine, B.P. 70239, 54506 Vand\oe uvre-l\`es-Nancy cedex, France}

\author{Beno\^\i t Roux~\orcidlink{0000-0002-5254-2712}}
\affiliation{Department of Biochemistry and Molecular Biology,  University of Chicago, Chicago, USA}
\alsoaffiliation{Department of Chemistry, University of Chicago, Chicago, USA}

\author{Christophe Chipot~\orcidlink{0000-0002-9122-1698}}
\email{chipot@illinois.edu}
\affiliation{Laboratoire de Physique et Chimie Théoriques, Unit\'e Mixte de Recherche n$^\circ$7019, Universit\'e de Lorraine, B.P. 70239, 54506 Vand\oe uvre-l\`es-Nancy cedex, France}
\alsoaffiliation{Department of Biochemistry and Molecular Biology,  University of Chicago, Chicago, USA}
\alsoaffiliation{Theoretical and Computational Biophysics Group, Beckman Institute, and Department of Physics,
University of Illinois at Urbana-Champaign, Urbana, USA}

\title{Committor-Guided Discovery of Physically Interpretable Collective Variables}

\abbreviations{}

\begin{document}

\newcommand{\note}[1]{{\color{magenta} #1}}
\newcommand{\mean}[1]{\left\langle #1 \right\rangle}
\newcommand{\xt}{\widetilde{x}}

\setlength{\abovedisplayshortskip}{-0.2cm}
\setlength{\abovedisplayskip}{-0.2cm}
\setlength{\belowdisplayshortskip}{0.2cm}
\setlength{\belowdisplayskip}{0.2cm}

\definecolor{JCTCGreen}{HTML}{007A42}

\allowdisplaybreaks

\begin{abstract}
Identifying collective variables (CVs) that retain the essential dynamics of rare molecular transitions while remaining physically interpretable is a central challenge in molecular simulation. Here, we introduce a committor-guided framework for extracting compact sets of interpretable CVs from broad pools of candidate molecular descriptors. After removing redundant variables, a neural-network approximation of the committor is used to estimate descriptor relevance and interactions, yielding candidate groups of coupled variables. The learned committor is then projected onto each reduced representation, and its dynamical quality is assessed from the convergence of the corresponding committor time-correlation function and its derivative toward the reactive flux. This provides a quantitative criterion for distinguishing dynamically meaningful CVs from redundant, secondary, or nuisance degrees of freedom. We apply the approach to systems of increasing complexity, including a triple-well model, $N$-acetyl-$N'$-methylalanylamide (NANMA) isomerization, trialanine conformational transitions, a supramolecularly catalyzed C--N coupling reaction, and chignolin folding. The method recovers established reaction coordinates in benchmark systems and reveals cases in which chemically intuitive coordinates alone provide an incomplete description of the transition. For chignolin, the resulting reduced representation further resolves distinct folding pathways that can be explored through path-based enhanced sampling. Overall, the framework translates the high-dimensional information encoded in a learned committor into a compact set of recognizable molecular coordinates, providing both an interpretable description of rare-event mechanisms and a practical basis for reaction-coordinate construction, enhanced sampling, and subsequent dimensionality-reduction approaches.
\end{abstract}

\section*{Introduction}

The dynamics of complex molecular systems unfolds in a high-dimensional space, where rare conformational transitions are separated by long periods of residence in metastable states.
Characterizing these transitions is particularly challenging because the relevant events are infrequently observed, while the many coupled degrees of freedom complicate their physical interpretation. A common strategy is to project the microscopic dynamics onto a restricted set of collective variables (CVs), namely, lower-dimensional descriptors that retain the information most relevant to the process of interest. Well-chosen CVs both reduce the complexity of the analysis and provide an interpretable representation of metastable states, transition pathways, and free-energy barriers. Their selection becomes particularly critical in CV-based enhanced sampling, where the bias acts directly on the chosen variables and achieving convergence remains challenging.~\cite{kang2026convergence} Sampling efficiency and convergence consequently depend strongly on whether these variables capture the degrees of freedom governing the transition. Incomplete CVs may leave hidden barriers unresolved, whereas redundant or irrelevant descriptors increase the dimensionality of the bias and compromise statistical efficiency~\cite{Comer2015_ABF,Zhang2018_hiddenBarriers}.

Traditionally, CVs have been selected from physically intuitive descriptors, such as interatomic distances, torsional angles, and coordination numbers. Although readily interpretable, their selection is largely heuristic and may overlook degrees of freedom essential to the transition. To overcome this limitation, data-driven approaches have been developed,~\cite{talmazan2026learning} ranging from PCA and tICA~\cite{amadei1993essential,molgedey1994separation,perez-hernandez2013} to nonlinear dynamical representations~\cite{bonati2021deep,mardt_vampnets_2018} and committor-based learning.~\cite{jung2023machine,kang2024Parrinello,Trizio2025,chen2023committor,chen_discovering_2023,strahan2023predicting,megias2025,chen2026,contreras2026learning,okada2026deep,tang_breaking_2026,mori2026deep,pigeon2026approximating} These methods provide systematic means of constructing reduced representations, but the resulting CVs often involve complex combinations of molecular descriptors whose physical interpretation is not straightforward. Moreover, learning from large pools of candidate descriptors can itself benefit from preliminary feature selection to reduce redundancy and computational complexity while retaining information relevant to rare molecular transitions. Earlier methods selected physical variables from candidate pools by how well they reproduce the committor, using neural networks with genetic-algorithm input selection,~\cite{MaDinner2005} likelihood maximization,~\cite{Peters2006,Peters2016} or feature importance with symbolic regression,~\cite{jung2023machine} or by removing mutually redundant order parameters.~\cite{Ravindra2020amino} The extent to which the selected descriptors preserve the kinetics of the transition, however, warrants a separate assessment.

Here, we introduce a committor-guided framework for identifying compact sets of physically interpretable CVs. Starting from a broad pool of molecular descriptors, we remove redundant variables and use a learned committor, the probability of reaching state B before state A, to estimate feature relevance and interactions. We then project the learned committor onto candidate CV sets and evaluate the convergence of the corresponding time-correlation functions. Complementing variational criteria such as the VAMP-2 score, which favors representations of dominant dynamical modes, our criterion focuses on a specific transition between metastable states A and B and assesses whether the selected CVs recover the reference reactive flux in the appropriate finite-lag regime.~\cite{wu2020variational,mardt_vampnets_2018,roux2022transition,chen2026} This analysis identifies dynamically informative groups of descriptors and guides their combination into compact representations.

The resulting CVs provide physically interpretable coordinates for mechanistic analysis and enhanced sampling. They can also support the construction of committor-consistent reaction coordinates~\cite{he_committor-consistent_2022,megias2025,chen2026,talmazan2026} or serve as an initial screening for subsequent dimensionality reduction and kinetic modeling. We evaluate the framework on systems of increasing complexity, including a model potential, peptide conformational transitions, a supramolecular catalytic reaction, and chignolin folding, to assess its robustness across different molecular mechanisms, descriptor spaces, and sampling conditions.

\section*{Methods}

\subsection*{Theory}

Rare molecular transitions are most usefully described in a reduced space only when the selected CVs retain the slow mode associated with exchange between the metastable states $A$ and $B$, while filtering fast orthogonal fluctuations that do not contribute to the reactive flux. For a candidate CV set $\Omega$, we denote the projected descriptors by $\mathbf z(\mathbf x)$ and the corresponding learned committor by $q(\mathbf z)$. Following the analysis reported in ref~\citenum{roux2022transition} we assess the dynamical quality of $\Omega$ through the time-correlation function of $q$ rather than through static separation of the end states alone.

For a sufficiently complete reduced representation, we assume that the propagator $ P_{\tau}(\mathbf z'|\mathbf z)$ over the lag time $\tau$ is approximately Markovian, and the committor satisfies

\begin{equation}
\left\{
\begin{array}{lll}
q(\mathbf z)
=
\displaystyle
\int {\rm d}\mathbf z' \,
q(\mathbf z') \,
P_{\tau}(\mathbf z'|\mathbf z), & \mathbf z\notin A\cup B,
\\[0.4cm]
q(\mathbf z) = 0, & \mathbf z\in A,
\\[0.4cm]
q(\mathbf z) = 1, & \mathbf z\in B .
\end{array}
\right.
\end{equation}
The corresponding committor correlation function is

\begin{equation}
C(\tau)
=
\frac{1}{2}
\left\langle
\left[
q(\tau)-q(0)
\right]^2
\right\rangle .
\end{equation}
In the following, $C(\tau)$ denotes the corresponding time-correlation
function for the quantity under consideration; when necessary, its
dependence is made explicit, as in $C[q;\tau]$ for the committor or
$C[I_B;\tau]$ for the basin indicator.
These correlation functions also provide a variational principle which can serve to optimize a trial committor function.~\cite{roux_string_2021,chen_discovering_2023,lorpaiboon2026}
After the short-time transient and before slow global relaxation becomes
important, $C(\tau)$ exhibits an approximately linear regime.\cite{roux2022transition} Within
this regime,

\begin{equation}
\left\{
\begin{array}{lll}
\dot{C}(\tau)
& = &
\displaystyle
\frac{d C(\tau)}{d\tau}\simeq J_{AB},
\\[0.4cm]
k_{AB}
& = &
\displaystyle
\frac{J_{AB}}{p_A},
\end{array}
\right.
\end{equation}
where $p_A$ is the equilibrium probability of the reactant basin. In
practice, we monitor the finite-lag slope and identify the regime in
which it reaches a stable plateau consistent with the reactive flux.

The rationale for using the convergence of $\dot{C}(\tau)$ as a CV-selection criterion follows from the spectral decomposition of the projected propagator.~\cite{tiwary2016spectral,roux2022transition} In an adequate reduced representation, the committor varies primarily along directions that describe progress between the metastable states, whereas fluctuations locally tangent to an isocommittor surface, for which $\mathbf{v}\cdot\nabla q \simeq 0$, do not appreciably change the probability of reaching $B$ before $A$. Provided that these orthogonal degrees of freedom relax sufficiently rapidly, they can be integrated out without significantly altering the reduced description of the transition. This distinction is local rather than necessarily associated with a fixed global coordinate: Along a curvilinear pathway, the directions of progress and orthogonal fluctuations vary. A variable may, therefore, contribute only in particular regions of configurational space, requiring CV sets to be assessed through the dynamics retained by their joint reduced representation rather than through individual coordinate directions alone. For reversible dynamics, the effective propagator is self-adjoint with respect to the equilibrium-weighted inner product. For an approximate committor $q^*$,\cite{roux2022transition}

\begin{equation}
\left\{
\begin{array}{rll}
\left\langle q^{\ast}(0) q^{\ast}(\tau) \right\rangle
&=&
\displaystyle
\sum_{k=1}^N   a_{k,\Omega}^2 \exp(-\mu_k \tau),
\\[0.6cm]
a_{k,\Omega}
&=& \left\langle q^{\ast}, \psi_k \right\rangle_{\pi}
\end{array}
\right.
\end{equation}
where $\psi_k(\bz)$ and $\mu_k$ are the eigenfunctions and relaxation rates of the effective propagator, respectively. In a two-state rare transition, the first non-stationary
mode $k=2$ represents the slow $A\rightleftharpoons B$ exchange, whereas higher modes ($k>2$) correspond to faster intra-basin or orthogonal relaxation.
In the case of an approximate committor function, the time-correlation function is not expected to be linear at short time. But if $q^{\ast}(\bz)$ has a large overlap with the slowest mode $\psi_2(\bz)$, then there
is an intermediate molecular lag-time $\tau_{\rm m} > \tau$ for which
$ e^{- \mu_2 \tau_{\rm m}} \approx 1$ while  $e^{-\mu_k \tau_{\rm m} } \ll 1$ for $k>2$.
Thus, the faster modes relax to zero for times on the order of $\tau_{\rm m}$, and the time-correlation function becomes approximately linear with a slope approaching the plateau associated with $J_{AB}$.\cite{roux2022transition}  At longer time lags, slow global relaxation causes a departure from this linear regime. Conversely, an incomplete CV set may leave appreciable spectral weight on higher modes, producing curvature in $C(\tau)$ and delayed convergence of its slope.

We, therefore, compare candidate CV sets by the rate and robustness with which $\dot{C}(\tau)$ reaches a statistically stable plateau within the relevant finite-time-lag regime. This criterion does not require the learned coordinate to be an exact committor; nevertheless, it provides a principled dynamical diagnostic for identifying CVs that improve the representation of the transition pathway and the associated free-energy landscape. Its reliability remains limited by sampling, the completeness of the initial descriptor pool, and the existence of a time-lag window over which the projected dynamics is sufficiently well behaved.

Finally, if the committor  $q$ expressed in a full set of CVs,
$(z_1,z_2,\dots,z_N)$, is known, its projection $q_{\mathrm{proj}}$ onto a reduced
subset of CVs $(z_1,\dots,z_n)$, with $n<N$, can be obtained by
conditional averaging over the omitted variables:

\begin{equation}
\begin{aligned}
& q_{\mathrm{proj}}(z_1, \dots, z_n)
= \\
& \frac{
\displaystyle \int {\rm d}z_{n+1} \cdots \int {\rm d}z_N \;
q(z_1, \dots, z_N)\,\pi(z_1, \dots, z_N)
}{
\displaystyle \int {\rm d}z_{n+1} \cdots {\rm d}z_N \;
\pi(z_1, \dots, z_N)
}.
\end{aligned}
\label{eq:projection}
\end{equation}

This quantity is the equilibrium conditional projection of the learned committor onto the retained variables. It coincides with the committor of a closed reduced description only to the extent that the projected dynamics can be treated as approximately Markovian over the time-lag regime of interest. In practice, this conditional average is estimated from sampled
configurations using the local regression introduced in the
following section.

\subsection*{Discovery of Collective Variables}

\begin{figure*}[ht!]
    \centering
    \includegraphics[width=\linewidth]{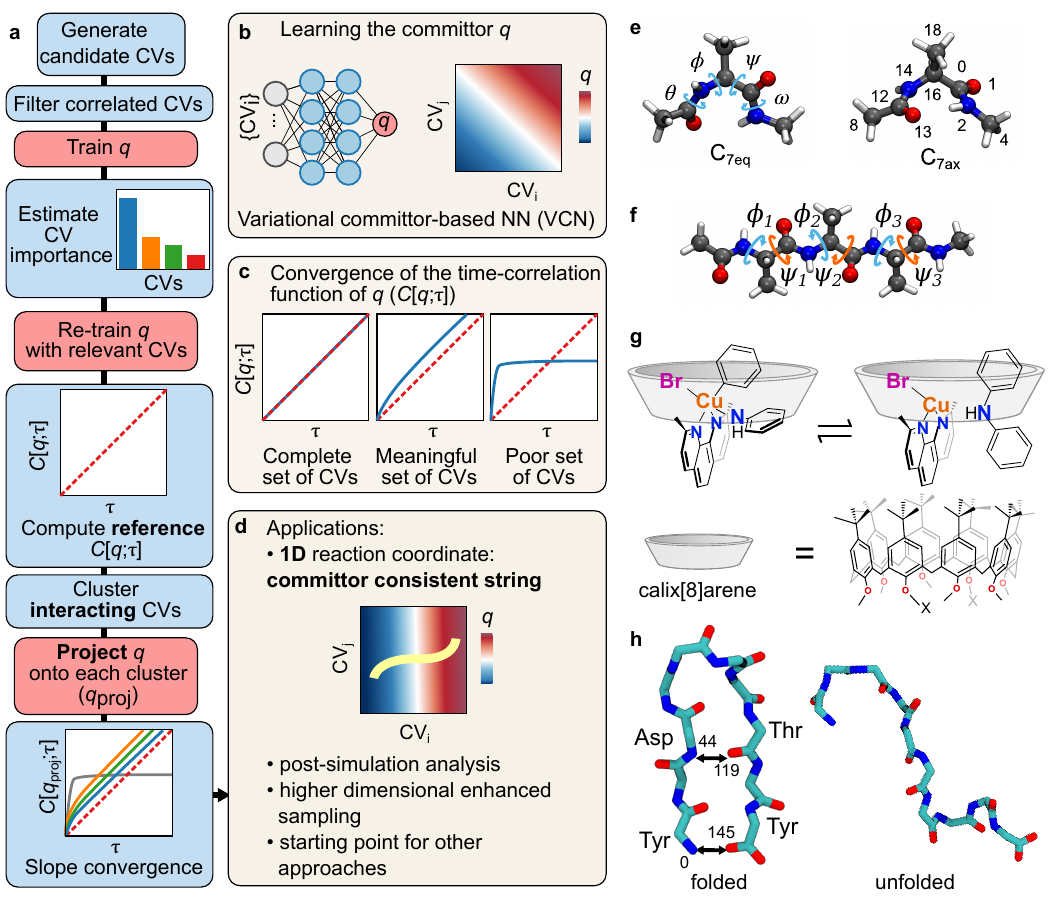}

    \caption{\footnotesize Committor-guided CV-discovery workflow.
    (a) Candidate CV generation, redundancy filtering, committor learning,
    feature ranking, interaction clustering, and dynamical assessment.
    (b) VCN architecture.
    (c) Expected convergence of $C[q;\tau]$ for complete, meaningful,
    and poor CV sets.
    (d) Applications of the selected CVs.
    (e--h) Systems investigated: NANMA, trialanine, Cu--calix[8]arene-catalysed C--N coupling, and chignolin. NANMA and trialanine are shown using ball-and-stick representations, with H in white, C in gray, O in red, and N in blue. Chignolin is shown in a stick representation using the same color scheme, except that C is shown in cyan.}

    \label{fig:figure1}
\end{figure*}

The workflow used to identify dynamically relevant CVs is summarized in \figref{fig:figure1}. We begin from a broad pool
of physically interpretable descriptors, remove strongly redundant
variables, estimate their relevance and interactions from a learned
committor model, and evaluate the resulting CV clusters through the convergence of $\dot{C}[q_{\mathrm{proj}};\tau]/p_A$, with $C$ defined in the Theory section.

The initial descriptor pool depends on the size and chemical complexity
of the system. For small molecules, it may approach a complete internal coordinate representation. For larger
biomolecular or supramolecular systems, the pool is constructed from
chemically interpretable quantities, including distances, contacts,
coordination numbers, torsions, root-mean-square deviations, and
structural order parameters. The outcome necessarily depends on whether
this initial pool contains the degrees of freedom required to describe
the transition.

Redundant descriptors are removed on the basis of their pairwise Pearson correlations. Correlated variables are reduced either by greedy screening or by clustering descriptors according to their absolute pairwise correlations. Periodic variables represented through sine and cosine components are treated as paired descriptors throughout the screening and clustering procedures. This preliminary reduction is not dynamically informed and is used only to avoid unnecessary duplication of the input variables.

A variational committor neural network (VCN) is then trained using the remaining descriptors (\figref{fig:figure1}b).~\cite{chen_discovering_2023}
The VCN was selected because it provides an efficient approximation of
the committor for relatively high-dimensional descriptor sets, although
the general workflow is not restricted to this architecture.
When biased trajectories are used, the effect of the bias on the dynamics must be accounted for in both committor learning and the evaluation of time-correlation functions. Following references~\citenum{chen_discovering_2023,megias2025,chen2026}, we employ the endpoint-reweighting approximation, whereby
configuration pairs separated by a time lag $\tau$ are
assigned a weight $\sqrt{w_t w_{t+\tau}}$, with
$w_t=\exp[\beta\delta W(\mathbf{x}_t)]$, where $\delta W$
is the converged biasing potential and
$\beta=(k_{\mathrm{B}}T)^{-1}$.
This approximation restricts the analysis to finite
time lags over which the reweighting remains valid.

Descriptor relevance is estimated from the partial dependence of the
pre-sigmoid output of the VCN,~\cite{hastie2009elements}  avoiding the compression of the model response near $q=0$ and $q=1$.
Descriptors with the highest relevance scores are retained, and the VCN is retrained using this reduced set. Hereafter, we refer to the committor learned from this retained high-dimensional descriptor representation as the reference committor, which serves as the internal reference for subsequent dimensionality-reduction analyses.

Pairwise feature interactions are estimated using the Greenwell
measure.~\cite{greenwell2018,fijalkowski2023pyartemis} The resulting
weighted interaction network is partitioned with the Louvain community-detection algorithm, yielding clusters of descriptors that may be informative only when considered jointly.~\cite{Blondel_2008} Alternative interaction measures may be used without changing the remaining workflow.~\cite{tsang2017detecting,Friedman_2008,Muschalik.2024b}

For each candidate set of CVs, the conditional projection of
the reference committor defined in Eq.~\ref{eq:projection}
is estimated using a local weighted $k$-nearest-neighbour
regression~\cite{hastie2009elements} in the standardized descriptor space. For a
configuration $i$, the projected committor is estimated as

\begin{equation}
    q_{\mathrm{proj}}(\mathbf{z}_i) =
    \frac{
        \sum_{j\in\mathcal{N}_i} w_j K_{ij} q_j
    }{
        \sum_{j\in\mathcal{N}_i} w_j K_{ij}
    },
    \label{eq:projected_committor_estimator}
\end{equation}
where $\mathcal{N}_i$ denotes the set of nearest neighbours
of configuration $i$ in the reduced CV space, $q_j$ is the
reference committor evaluated at configuration $j$, $w_j$ is the statistical weight associated with
configuration $j$, and $K_{ij}$ is a Gaussian distance weight. For unbiased trajectories, $w_j=1$.
This estimator allows the projected committor to be
evaluated without retraining the VCN for each candidate
set of CVs. Unless otherwise specified, all projected-committor
analyses reported herein employ this estimator. Numerical
details of the regression are provided in the SI. Direct
retraining of the VCN on individual CV sets may also be
performed as a check of the projected-committor approximation.

\subsubsection*{Convergence and Ranking Criteria}

The projected committor associated with each interaction cluster is
evaluated by comparing the normalized derivative
$\dot{C}[q_{\mathrm{proj}};\tau]/p_A$ with the rate constant obtained from the reference committor, evaluated on the same configurations and with the same statistical weights. Where an independent, committor-free estimate is available, the reference rate constant agrees with it to within 20\%~\cite{chen2026,Lindorff-Larsen2011fold} (Table~S6).

Derivatives are estimated using first-order $\ell_1$ trend filtering to obtain a piecewise-linear representation of each correlation curve.~\cite{kim2009ell_1,Tibshirani_2014,
diamond2016cvxpy,agrawal2018rewriting} A robust Huber loss is employed to reduce sensitivity to outliers,~\cite{huber1992robust} and the
regularization strength is set, for each system, to the noise level of its correlation curves, so that comparable smoothing is applied to all candidate CV sets (see SI).

Agreement with the reference rate constant is defined by requiring
$\dot{C}[q_{\mathrm{proj}};\tau]/p_A$ to remain within a prescribed tolerance of the reference rate constant (see Supporting Information, or SI). Isolated points satisfying this condition are not considered evidence of convergence. Convergence is assigned only when the agreement persists over a contiguous time-lag interval lasting at least
the prescribed minimum duration.
Clusters are ranked primarily by the fraction of the analyzed interval
occupied by the longest contiguous interval of sustained agreement. Earlier convergence and a
smaller deviation from the reference derivative are used as secondary
criteria. This ranking, however, has a limited resolution. Several CV sets may sustain agreement with the reference rate over comparable lag-time intervals, and small differences in rank then provide limited evidence for preferring one set over another.

The uncertainty of the reference rate constant is estimated by block-bootstrap resampling to
account for temporal correlations in the trajectory. Replicates sample contiguous trajectory blocks with replacement,
and time-lagged pairs crossing artificial block junctions are excluded.
The reported reference-rate uncertainty is the standard deviation of the bootstrap
slope estimates. When several block sizes are examined, the largest one
is retained for the final analysis. We used twice the bootstrap standard deviation ($2\sigma$) as the agreement tolerance and examined the sensitivity of CV selection to this choice at $1\sigma$ and $3\sigma$ (Figure~S1).

System-specific screening, feature-retention and interaction-clustering parameters, VCN architectures and training settings, model-selection procedures, regression parameters, time-lag intervals, minimum persistence criteria, and bootstrap settings are reported in the SI.

\subsubsection*{Analysis of the Separatrix of the Projected Committor}

The separatrix analysis is performed as a complementary diagnostic after the
dynamically relevant CVs have been identified. It is not used to select
or reject candidate clusters during the primary ranking procedure.
It assesses transition-state resolution relative to the same learned reference committor, rather than independently validating that model or CV selection, whereas the rate criterion assesses kinetics over the analyzed finite-time-lag window.

Following the committor-distribution analysis introduced by Chandler et al.,~\cite{geissler1999,bolhuis_reaction_2000} $P(q')$ is defined as the distribution of reference-committor values for configurations with projected committor near $0.5$. Its modality and standard deviation characterize transition-state resolution, and a narrow distribution near $0.5$ supports consistency with the reference transition-state region.

This test requires sufficient sampling near the projected separatrix
and adequate coverage of fluctuations orthogonal to the selected CVs.
For biased trajectories, it should be interpreted only when the
corresponding equilibrium ensemble can be reconstructed reliably.
Broadening may reflect unresolved variation, finite sampling, or local projection error, and does not automatically indicate failure of a CV set. Independent shooting validation instead compares learned committors with empirical commitment probabilities; dispersion in these comparisons reflects residual prediction errors and finite-trajectory uncertainty.\cite{falkner2024shooting,kawashima2025hyperparameter,breebaart2026understanding,tang_breaking_2026} Dispersion in shooting comparisons does not itself explain the projected-separatrix distribution.

The gradient norms in the SI (Figure~S14) show system-dependent reference-committor sensitivity in the full descriptor space, which may amplify finite-sampling and local-averaging effects, albeit does not alone identify variation unresolved by the retained CVs. We also display the same reference-committor values as
$\operatorname{logit}(q)=\ln[q/(1-q)]$ (Figures~S15--S19), which expands
values near 0 and 1, and helps distinguish central populations from tails. This transformation preserves committor information, but central peaks must be interpreted in light of the change in the probability density.

\subsection*{Computational details}

Classical molecular dynamics (MD) simulations performed in this work used NAMD 3.0.1~\cite{Phillips2020}
and the Colvars library,~\cite{Fiorin2024} with WTM-eABF~\cite{fu_taming_2019} employed for biased sampling.
Complete simulation protocols, system-specific sampling parameters,
basin definitions, VCN training settings, and analysis parameters are
reported in the SI. All the three-dimensional graphical models of the molecular systems were rendered using VMD.~\cite{Humphrey1996}

\section*{Results and discussion}

\subsection*{Triple-well potential}

\begin{figure}[ht!]
    \centering
    \includegraphics[width=\linewidth]{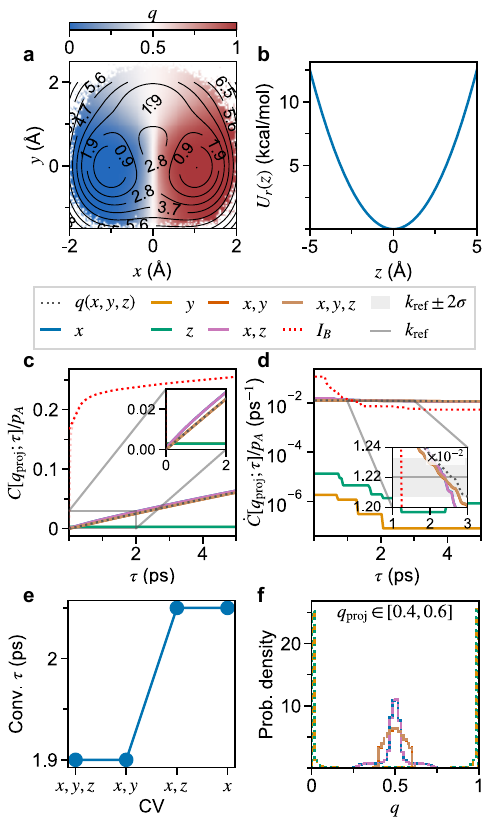}
    \caption{
    \footnotesize Validation on the triple-well potential. (a) Potential-energy landscape and reference committor in the $(x,y)$ plane. (b) Harmonic potential along the nuisance variable $z$. (c,d) Committor time-correlation functions and their slopes for different CV sets. (e) Corresponding convergence times, ordered by rank. (f) Distribution of the reference committor $q$ for configurations with $q_{\mathrm{proj}}\in[0.4,0.6]$.}
    \label{fig:tw}
\end{figure}

First, we considered a modified two-dimensional triple-well potential in
$(x,y)$, defined in the SI (\figref{fig:tw}a), and
extended it with a third, nuisance variable, $z$, restrained by a harmonic
potential centered at 0~\AA\ (\figref{fig:tw}b). We investigated the transition of a particle between the two main minima, located at $x=-1$~\AA, $y=0$~\AA, $z=0$~\AA~and $x=1$~\AA, $y=0$~\AA, $z=0$~\AA. This transition can proceed through two distinct routes, (i) a  direct pathway involving a higher free-energy barrier, and (ii) an alternative pathway that crosses two lower barriers, while passing through an intermediate local minimum.~\cite{huo1997,megias2025,chen2026}

When the three variables were considered individually, neither $y$ nor $z$ improved the convergence of $\dot{C}[q_\mathrm{proj};\tau]$ relative to the basin indicator function (see \figref{fig:tw}c,d). Moreover, the corresponding normalized slopes $\dot{C}/p_A$ did not converge to the reference rate constant (see \figref{fig:tw}c,d).~\cite{chen2026} By contrast, projecting the reference committor onto $x$ markedly accelerated the convergence of $\dot{C}[q_\mathrm{proj};\tau]$, and the converged normalized slope recovered the reference rate constant (see \figref{fig:tw}c,d). After identifying $x$ as the dominant descriptor of the transition, we then examined whether the addition of either $y$ or $z$ would further improve the projected representation. A measurable improvement was observed for $q_\mathrm{proj}(x,y)$, whereas $q_\mathrm{proj}(x,z)$ produced a $C[q_\mathrm{proj};\tau]$ essentially indistinguishable from that obtained with $q_\mathrm{proj}(x)$. Finally, adding $z$ to the combined $(x,y)$ representation did not further accelerate the relaxation of $\dot{C}[q_\mathrm{proj};\tau]$.

Thus, in this simple test case, the proposed approach correctly identifies $z$ as a nuisance variable, ranks $x$ as the primary dynamically relevant descriptor, and detects the additional contribution of $y$ to the transition dynamics. The same conclusions were reached by retraining the VCN with each
individual set of CVs (see SI), lending support to the use of $q_\mathrm{proj}$ in lieu of retraining the committor model each time.

\subsection*{\texorpdfstring{$N$--Acetyl--$N^\prime$--methylalanylamide}{N-Acetyl-N'-methylalanylamide}}

\begin{figure}[ht!]
    \centering
    \includegraphics[width=\linewidth]{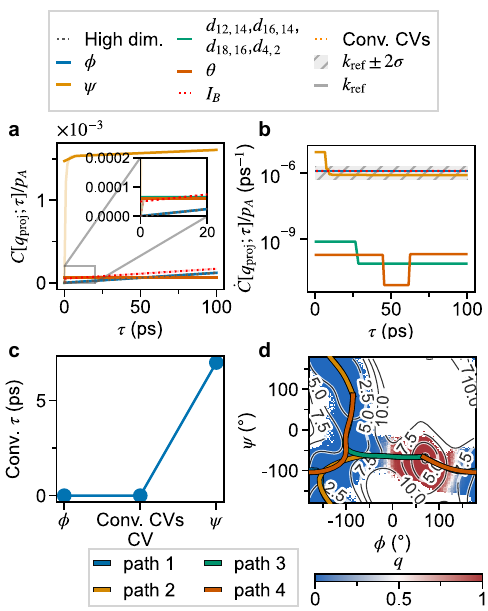}
    \caption{
    \footnotesize CV discovery for NANMA isomerization. (a,b) Time-correlation functions and their slopes for the reference committor (High dim.) and its projections onto different CV sets, including the union of the converged sets (Conv. CVs). (c) Convergence times of the converged CV sets, ordered by rank. (d) Learned converged committor and transition pathways projected onto the $(\phi,\psi)$ plane.}

    \label{fig:nanma}
\end{figure}

We then considered the isomerization of $N$-acetyl-$N'$-methylalanylamide (NANMA, also known as alanine dipeptide)
in vacuum between the C$_\mathrm{7eq}$ and C$_\mathrm{7ax}$
conformations (\figref{fig:figure1}e). Owing to its low dimensionality
and well-characterized mechanism, this system provides a useful
benchmark for assessing whether relevant CVs can be recovered from
a broad internal-coordinate representation. Bond-angle-torsion (BAT) coordinates were
utilized, being readily available in existing software
libraries.~\cite{bat1,bat2} The analysis employed an unbiased MD
trajectory with limited sampling of the transition region.
Correlation screening, importance ranking, and interaction
clustering yielded four candidate groups (Figure~S8).
The learned NANMA committor was also assessed against commitment
probabilities estimated from independent shooting simulations
(Figure~S3).

Among these groups, projections onto the backbone dihedral angles, $\phi$
and $\psi$, recovered the reference rate constant, whereas the
remaining groups did not satisfy the convergence criterion
(\figref{fig:nanma}a--c). The projection onto $\phi$ reached sustained
agreement more rapidly than that onto $\psi$, and its convergence
time was indistinguishable from that of the combined $(\phi,\psi)$
representation at the resolution of the present analysis.
Accordingly, $\phi$ alone is sufficient to recover the reference
rate within the statistical uncertainty and time-lag resolution
available here. This result is consistent with previous studies
identifying $\phi$ as the predominant coordinate for the slow
isomerization and recovering its kinetics using $\phi$ alone.~\cite{wang_pastfuture_2019,zou2025gnnspib}
Nevertheless, $\psi$ remains informative in its own right, as its
projection also recovers the reference rate after a longer
transient, and it provides an additional coordinate for resolving
the conformational rearrangements and alternative pathways in
the $(\phi,\psi)$ free-energy landscape.

The distinction between the resolution of the present kinetic
criterion and a complete description of the transition is also
relevant to $\theta$ (\figref{fig:figure1}e). Although identified as
important during the initial descriptor ranking, $\theta$ alone
does not recover the reference rate, and its omission introduces
no appreciable discrepancy in the correlation functions over the
analyzed time-lag range (\figref{fig:nanma}a,b). These observations
do not exclude its established contribution to the committor
and transition-state ensemble, identified in previous
studies.~\cite{bolhuis_reaction_2000,kang2024Parrinello}
Rather, they indicate that this contribution is not resolved as
an additional requirement by the present finite-time-lag rate criterion.

For subsequent enhanced sampling and pathway analysis, we, therefore,
retained $(\phi,\psi)$ as a practical reduced representation.
The obtained committor map and transition pathways are shown in
\figref{fig:nanma}d, and are in agreement with the results reported by previous
studies.~\cite{megias2025,chen2026} Sampling refinement and pathway
identification followed the approach described in
ref~\citenum{chen2026}.

\subsection*{Trialanine}

\begin{figure}[ht!]
    \centering
    \includegraphics[width=\linewidth]{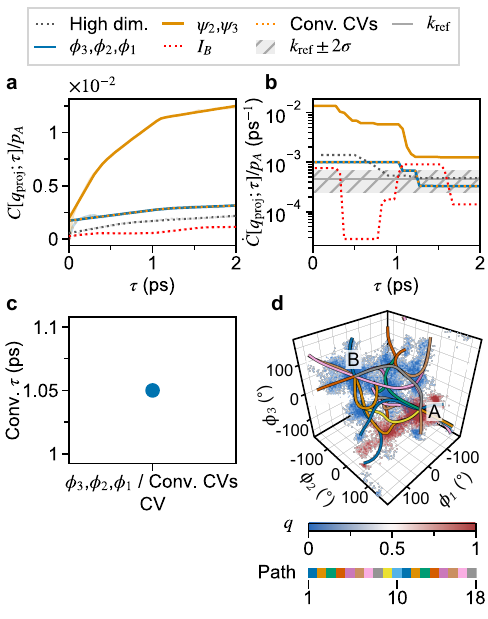}
    \caption{
    \footnotesize CV discovery for trialanine. (a,b) Time-correlation functions and their slopes for the reference committor (High dim.) and its projections onto different CV sets, including the union of the converged sets (Conv. CVs). (c) Convergence times of the converged CV sets, ordered by rank. (d) Learned converged committor in the $(\phi_1,\phi_2,\phi_3)$ space, showing basins $A$ and $B$ and the identified transition pathways.}

    \label{fig:triala}
\end{figure}

As an additional illustration, we examined the conformational equilibrium of trialanine, a system in which the transition is known to involve the coupled rearrangement of the three backbone dihedral angles $\phi_1$, $\phi_2$, and $\phi_3$~\cite{tiwary2016spectral} (see \figref{fig:figure1}f). This process can occur through more than 20 mechanistically distinct pathways, representing a significant increase in complexity compared to NANMA.~\cite{chen_companion_2022,contreras2026learning} We further assessed the sensitivity of the approach to the quality of the available sampling and to the use of biased trajectories, both of which are persistent issues in practical applications. We, therefore, employed a biased WTM-eABF simulation performed along a deliberately suboptimal and degenerate pair of CVs, namely the RMSDs with respect to conformations A and B, as the starting point of the CV-discovery workflow. The suitability of such an initialization for iterative committor learning and pathway identification has previously been demonstrated across several molecular systems, including trialanine.~\cite{chen2026} Given the increase in dimensionality, we chose to use the set of all dihedral angles of trialanine as candidate CVs, instead of starting from all the internal coordinates. This choice was made to enable direct comparison with a reference, although other initial descriptor pools, such as the set of all interatomic distances, could in principle be used. The filtering, importance-ranking, and interaction-clustering steps already substantially reduce the dimensionality of the problem, singling out the $\phi_1$, $\phi_2$, $\phi_3$, $\psi_2$, and $\psi_3$ backbone dihedral angles (see \figref{fig:figure1}f, \figref{fig:triala}a,b and Figure~S9). Interaction clustering groups the three backbone dihedral angles $\phi_1$, $\phi_2$, and $\phi_3$ into a single candidate representation. The normalized committor-correlation slope obtained by projecting the reference committor onto this joint representation reaches sustained agreement with the reference rate constant, whereas the $(\psi_2,\psi_3)$ representation does not satisfy the convergence criterion (\figref{fig:triala}a,b). It should be noted that the correlation functions are computed from reweighted biased trajectories, which only approximate the unbiased dynamics. The reference rate constant therefore serves as an internal benchmark for comparing CV sets, rather than as an estimate of the isomerization rate, which is more than one order of magnitude lower when estimated from unbiased shooting trajectories initiated along the converged committor-consistent pathways~\cite{chen2026} (Figure~S13). Although the importance analysis identifies $\psi_2$ and $\psi_3$ as relevant descriptors, the dynamical analysis indicates that their contribution to the transition is minor, consistent with the predominant role of the three $\phi$ dihedral angles established by Tiwary and co-workers.~\cite{tiwary2016spectral} Accordingly, the analysis recovers the coupled backbone rearrangement identified in previous studies,~\cite{chen2026} despite the use of initial sampling biased along suboptimal coordinates.

These results suggest the practical applicability of the method: Meaningful CVs can be recovered from biased simulations performed along suboptimal coordinates, provided that the sampled conformations retain information about the transition. This feature makes the approach naturally compatible with iterative workflows, in which an initial imperfect sampling is used to identify improved CVs, which are then employed to refine the enhanced-sampling strategy. In \figref{fig:triala}d, we show the converged outcome of this iterative refinement, obtained using the approach described in ref~\citenum{chen2026}.

\subsection*{C--N coupling with a supramolecular Cu-calix[8]arene catalyst}

\begin{figure}[ht!]
    \centering
    \includegraphics[width=\linewidth]{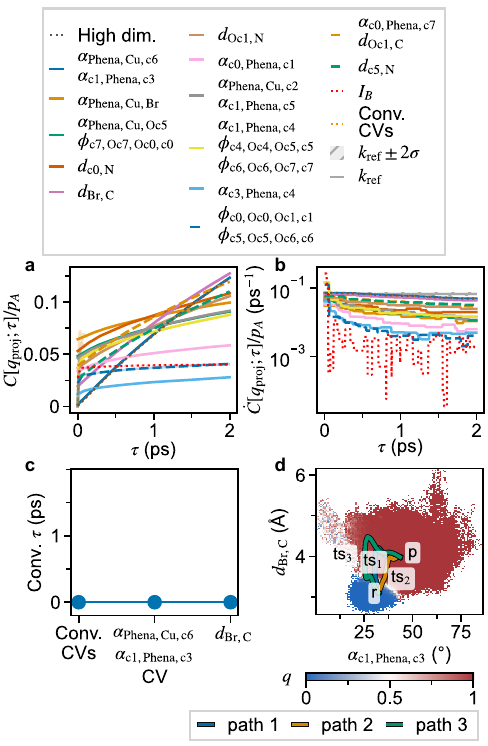}

    \caption{\footnotesize CV discovery for the Cu--calix[8]arene-catalysed C--N coupling reaction. (a,b) Time-correlation functions and their slopes for the reference committor (High dim.) and its projections onto different CV sets, including the union of the converged sets (Conv. CVs). (c) Convergence times of the converged CV sets, ordered by rank. (d) Learned committor projected onto $d_{\mathrm{Br,C}}$ and $\alpha_{\mathrm{c1,Phena,c3}}$, showing the identified pathways and transition-state regions.}

    \label{fig:calixarene}
\end{figure}

As a more complex test case, we examine the C--N coupling reaction between phenyl bromide and aniline within the cavity of a supramolecular Cu-calix[8]arene catalyst (see \figref{fig:figure1}g). For this system, we chose as candidate CVs the large set described in a previous work, where a total of 253 distances, 47 valence angles and 8 dihedral angles were defined between the heteroatoms and the center of mass of the aromatic moieties~\cite{TalmazanCalexarene2025} (see Figure~S4). After the initial pruning steps, the remaining uncorrelated, dynamically important CVs are a mixture of geometric features describing both the conformational flexibility of the calixarene and the bond breaking and forming occurring during the reaction. The corresponding dynamical analysis is summarized in \figref{fig:calixarene}.
It is noteworthy that the ostensibly more chemically intuitive CVs defined by the $d_{Cu,C}$, $d_{Cu,N}$ and $d_{C,N}$ distances are not the most informative according to the committor-correlation criterion. In stark contrast, the surrogate $d_{Br,C}$ distance, which implicitly captures both Cu--C bond dissociation and C--N bond formation, emerges as a more meaningful descriptor.

\begin{figure}[ht!]
    \centering
    \includegraphics[width=\linewidth]{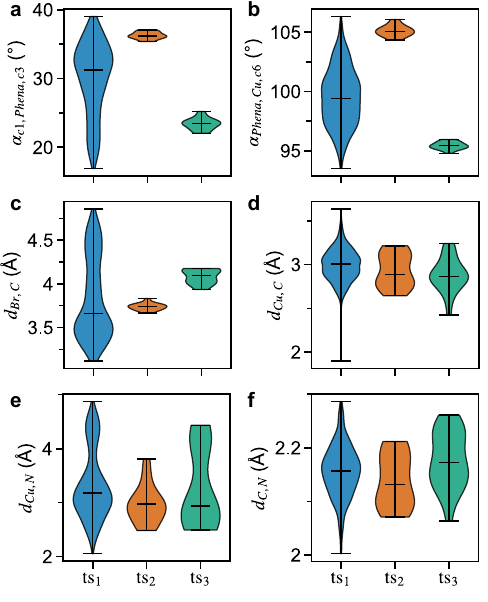}

    \caption{\footnotesize Structural characterization of the transition-state regions identified for the Cu--calix[8]arene-catalysed C--N coupling reaction. Distributions of (a) $\alpha_{\mathrm{c1,Phena,c3}}$, (b) $\alpha_{\mathrm{Phena,Cu,c6}}$, (c) $d_{\mathrm{Br,C}}$, (d) $d_{\mathrm{Cu,C}}$, (e) $d_{\mathrm{Cu,N}}$, and (f) $d_{\mathrm{C,N}}$ for the three transition-state regions (ts$_1$, ts$_2$ and ts$_3$) resolved in the converged CV space.}

    \label{fig:calixarene_ts}
\end{figure}

The dynamical analysis above provides the primary criterion for identifying the relevant CVs. To assess the physical information encoded by these variables, we subsequently performed a structural analysis of the three transition-state regions resolved in the converged CV space (\figref{fig:calixarene_ts}). The distributions of the chemically intuitive bond-forming and bond-breaking coordinates, $d_{\mathrm{Cu,C}}$, $d_{\mathrm{Cu,N}}$, and $d_{\mathrm{C,N}}$, overlap substantially among the three regions (\figref{fig:calixarene_ts}d--f). These coordinates alone, therefore, do not resolve the structural heterogeneity of the transition-state ensemble identified in the reduced space. Consequently, a description restricted to these distances would obscure the distinction between the alternative transition-state sub-ensembles, and may be insufficient to promote their complete sampling when used as biasing coordinates. As observed for NANMA, recovery of the reference rate constant does not necessarily imply that the selected representation resolves the structural heterogeneity of the transition-state ensemble. Although the $d_{\mathrm{Br,C}}$ distance and the group of two angular descriptors independently satisfy the kinetic convergence criterion, their combination provides additional mechanistic resolution by distinguishing alternative transition-state sub-ensembles.

Inspection of the selected coordinates provides a structural interpretation of the differences between these sub-ensembles. In particular, the angular CVs describe distinct conformational arrangements of the calix[8]arene cage that can be interpreted in terms of its tilt and opening, while $d_{\mathrm{Br,C}}$ reports on the progress of the chemical transformation (\figref{fig:calixarene_ts}a--c). Their dynamical relevance is instead supported by the committor-correlation analysis: $C[q_{\mathrm{proj}};\tau]$ obtained by projecting the reference committor onto $d_{\mathrm{Br,C}}$, $\alpha_{\mathrm{Phena,Cu,c6}}$, and $\alpha_{\mathrm{c1,Phena,c3}}$ closely reproduces $C[q;\tau]$ obtained from the full set of CVs (\figref{fig:calixarene}a--c). Together, these results indicate that the reduced representation retains the principal dynamical information, while providing a physically interpretable description of the conformational and chemical rearrangements associated with the reaction.

\subsection*{Chignolin}

\begin{figure}[tp]
    \centering
    \includegraphics[width=\linewidth]{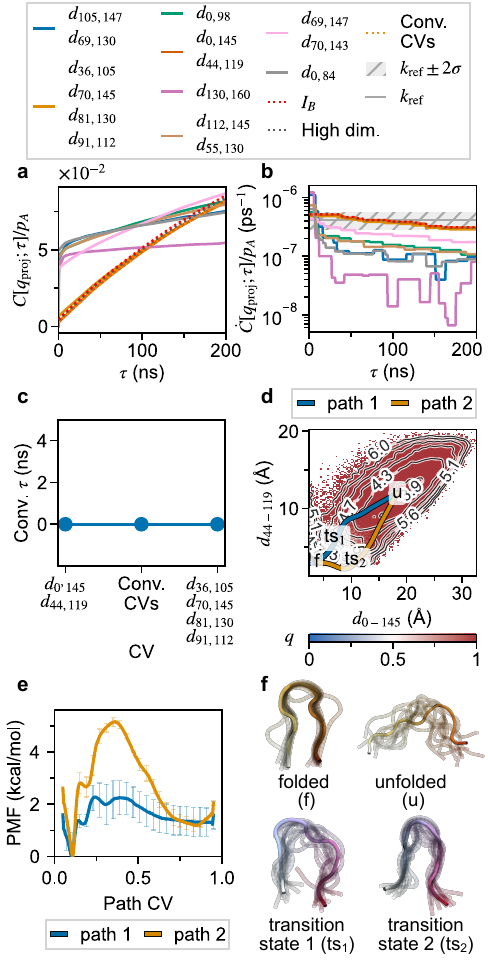}

    \caption{
    \footnotesize CV discovery and pathway analysis for chignolin folding. (a,b) Time-correlation functions and their slopes for the reference committor (High dim.) and its projections onto different CV sets, including the union of the converged sets (Conv. CVs). (c) Convergence times of the converged CV sets, ordered by rank. (d) Learned committor projected onto $d_{0,145}$ and $d_{44,119}$, with free-energy contours and the two folding pathways. (e) Mean WTM-eABF potential of mean force (PMF) profiles along the two PCVs. Error bars indicate the estimated standard error of the mean calculated from non-overlapping 50 ns segments of sampling after self-convergence (see Figure~S20). (f) Representative folded, unfolded, and transition-state ensembles.}
    \label{fig:chignolin}
\end{figure}

As a final illustration, we consider the reversible folding
of the mini-protein chignolin, in its CLN025 variant (sequence YYDPETGTWY), into its native $\beta$-hairpin structure,
using the 106-$\mu$s unbiased trajectory generated by D.~E.~Shaw Research~\cite{Lindorff-Larsen2011fold}
as the initial sampling for CV discovery. We applied our approach by first constructing a pool of candidate variables containing all distances between hydrogen-bond donor and hydrogen-bond acceptor atoms. From this set, we identified the hydrogen-bond distance between the backbone N atom of Asp3 and the backbone O atom of Thr8, $d_{44,119}$. This distance had already been hand-selected in previous studies,~\cite{Oshima2019replica,Chen2021} providing independent support for the automatic selection procedure.

The interaction analysis further revealed that $d_{44,119}$ is coupled to the end-to-end distance $d_{0,145}$, which, collectively, track the formation of the hydrophobic core during folding. Together, these variables capture the two structural events that are central to chignolin folding, that is the formation of the turn, and the collapse of the hydrophobic core.

Interestingly, an alternative group of four interatomic distances also recovers the reference reactive flux within the available time-lag resolution. This observation highlights a limitation of the initial correlation-based redundancy screening, which identifies pairwise statistical correlations, but does not necessarily eliminate alternative combinations of descriptors encoding overlapping dynamical information. More sophisticated screening strategies accounting for nonlinear and multivariate dependencies could mitigate this limitation. Consequently, distinct CV sets may satisfy the same kinetic convergence criterion without being equally compact or physically interpretable. Indeed, dynamical sufficiency does not imply uniqueness or minimality, as multiple reduced representations may retain the information required to describe the same transition. In the present case, the two-dimensional representation defined by distances $d_{0,145}$ and $d_{44,119}$ is preferred because it offers a more concise and physically transparent description of the folding mechanism, directly associated with turn formation and molecular compaction. Using these descriptors, we identified two committor-consistent strings (CCSs),~\cite{he_committor-consistent_2022,chen2026} corresponding to two distinct folding pathways, which were then used to run path-collective-variable (PCV) simulations.~\cite{branduardi_b_2007} The resulting free-energy profiles, shown in \figref{fig:chignolin}e, are compatible with those reported in refs~\citenum{yang2024learning} and \citenum{chatterjee2025}. However, in contrast to the one-dimensional CV used in those studies, the present description explicitly resolves competing folding routes and enables their separate sampling.

The existence of two pathways is consistent with previous studies, which identified two possible mechanisms for chignolin folding.~\cite{yang2024learning,megias2025,kang2024Parrinello} In one pathway, turn formation precedes hydrophobic collapse, whereas in the other the order of these two events is reversed, as illustrated by path 1 and path 2 in \figref{fig:chignolin}d,e,f. The free-energy barrier along path 1, in which the turn forms before the hydrophobic core, is lower than that along path 2. Because the two profiles are computed along different path CVs, this comparison does not by itself establish which route carries the larger reactive flux. A preference for path 1 is, however, consistent with earlier computational investigations performed in similar conditions.~\cite{megias2025,talmazan2026selfadaptivetube,harada2011}

\section*{Conclusions}

We have introduced a committor-guided framework for identifying physically interpretable CVs from a broad set of candidate molecular descriptors. Rather than relying exclusively on feature importance, or structural correlations, the approach evaluates whether a reduced set of variables retains the dynamics relevant to a specific transition. The convergence of the projected committor-correlation slope toward the reference reactive flux provides a quantitative criterion for distinguishing dynamically meaningful CVs from redundant, secondary, or nuisance degrees of freedom. Across systems of increasing complexity, the framework recovers established reaction coordinates and identifies less obvious combinations of descriptors that provide interpretable representations of competing transition pathways.

The proposed approach, nevertheless, presents limitations. The dynamical assessment requires a finite-time-lag regime over which memory effects associated with omitted degrees of freedom have sufficiently decayed.\cite{roux_string_2021,roux2022transition,best2005reaction} Even within this regime, agreement with the reference reactive flux does not guarantee adequate resolution of the transition-state ensemble or competing pathways. Our ability to discriminate between CV sets depends on the statistical uncertainty of the reference rate and the prescribed convergence tolerance, as well as on the quality of the available sampling, the accuracy of the learned reference committor, and the completeness of the initial descriptor pool. Moreover, screening based on pairwise correlations may overlook nonlinear and multivariate redundancies. To mitigate the limitations associated with sampling and committor learning, we advocate an iterative strategy in which we use the identified CVs to refine the sampling and subsequently reassess the reduced representation.

An additional limitation of the present formulation is its reliance on a two-state committor, whereas complex biomolecular processes may involve multiple metastable states and competing transitions. Recent developments in variational multistate-committor learning provide a principled extension to such systems, enabling state-specific commitment probabilities and multistate kinetics to be learned within a unified framework~\cite{louwerse2024information,tang2026multistate}. Incorporating this formulation in the present scheme could enable the identification of distinct reaction coordinates associated with competing transitions in complex kinetic networks.

Beyond the applications examined here, the selected descriptors can provide a physically informed input space for subsequent nonlinear dimensionality-reduction or reaction-coordinate-learning approaches, reducing the number of candidate variables, while retaining a direct connection to the molecular structure. Conversely, the same dynamical criterion could be applied to CVs lacking direct physical interpretability, including learned latent coordinates, to assess their ability to reproduce the reference reactive flux, and guide the selection of reduced representations for a given transition.

\section*{Data and Software Availability}

The implementation of the committor-guided CV-discovery framework is available at \url{https://github.com/ChenGiuseppe/cv-discovery}, together with the triple-well data used in this work. The chignolin trajectory is available from D.~E.~Shaw Research upon request. All other data are available from the authors upon request.

\vspace*{0.8cm}

\begin{suppinfo}

\section*{\large Supporting Information}

Computational details; basin definitions; VCN training and
projected-committor methodology; shooting-based committor validation;
rate estimation and uncertainty analysis;
system-specific CV-discovery parameters; descriptor definitions, correlation
screening, feature-importance and interaction analyses; projected-separatrix
analyses; and free-energy convergence tests.

\end{suppinfo}

\vspace*{0.8cm}
\begin{acknowledgement}

C.C. acknowledges the European Research Council (project 101097272 ``MilliInMicro''). B.R. acknowledges support from the National Institutes of Health (grant R35-GM152124) and the National Science Foundation (grant MCB-2309048).

\end{acknowledgement}

{\footnotesize
\setlength{\bibsep}{0.0pt}
\bibliography{references}
}

\end{document}

%% file: newcommand.tex
\newcommand{\bz}{{\bf z}}

\newcommand{\beq}{\begin{equation}}
\newcommand{\eeq}{\end{equation}}

\def\bal#1\eal{\begin{align}#1\end{align}}